\documentclass[conference,a4paper]{IEEEtran}
\IEEEoverridecommandlockouts
\usepackage{cite}
\usepackage{amsmath,amssymb,amsfonts}
\usepackage{amsthm,bm}
\usepackage{algorithm,algpseudocode}
\usepackage{graphicx}
\usepackage{textcomp}
\usepackage{xcolor}
\usepackage{xurl}
\usepackage{enumerate}
\def\BibTeX{{\rm B\kern-.05em{\sc i\kern-.025em b}\kern-.08em
    T\kern-.1667em\lower.7ex\hbox{E}\kern-.125emX}}

\newcommand{\secref}[1]{Section-\ref{#1}}
\newcommand{\figref}[1]{Fig.-\ref{#1}}
\newcommand{\tabref}[1]{Tab.-\ref{#1}}
\newcommand{\algoref}[1]{Alg.-\ref{#1}}

\theoremstyle{definition}

\usepackage{todonotes}

\begin{document}

\title{A Network Tomography Approach to Impute Missing OD-Data in an IP/MPLS Network}

\author{\IEEEauthorblockN{1\textsuperscript{st} Claudio RISSO}
\IEEEauthorblockA{\textit{Instituto de Computaci\'on} \\
\textit{Facultad de Ingenier\'{\i}a, UdelaR}\\
Montevideo, Uruguay \\
crisso@fing.edu.uy.}
\and
\IEEEauthorblockN{2\textsuperscript{nd} Juan Pablo CUELLO}
\IEEEauthorblockA{\textit{\'Area T\'ecnica Internacional} \\
\textit{ANTEL, Uruguay}\\
Montevideo, Uruguay \\
jpcuello@antel.com.uy}
\and
\IEEEauthorblockN{3\textsuperscript{rd} Eduardo GRAMP\'IN}
\IEEEauthorblockA{\textit{Instituto de Computaci\'on} \\
\textit{Facultad de Ingenier\'{\i}a, UdelaR}\\
Montevideo, Uruguay \\
grampin@fing.edu.uy}
\and
\IEEEauthorblockN{4\textsuperscript{rd} Maximiliano LUCERO}
\IEEEauthorblockA{\textit{Instituto de Computaci\'on} \\
\textit{Facultad de Ingenier\'{\i}a, UdelaR}\\
Montevideo, Uruguay \\
mlucero@fing.edu.uy}}

\maketitle

\begin{abstract}
Accurate estimation of the origin--destination (OD) traffic matrix between Points-of-Presence (PoPs) is essential for the operation and planning of IP/MPLS transit networks. 
In such networks, the OD matrix corresponds to the traffic carried by Label Switched Paths (LSPs). 
However, unlike physical interfaces, LSP statistics are neither fully standardized nor consistently reliable. 
This paper proposes a novel methodology for estimating OD traffic by combining partial and potentially unreliable LSP measurements with accurate interface traffic statistics. 
Real-world measurements are used to characterize traffic patterns, while the proposed model is evaluated using synthetic datasets calibrated against these observations. Experimental results demonstrate that the method accurately reconstructs OD traffic despite incomplete and imperfect LSP measurements.
\end{abstract}
\begin{IEEEkeywords}
Data Science, MPLS forwarding, Tomography
\end{IEEEkeywords}

\section{Introduction}
Network tomography studies the inference of internal network characteristics from indirect measurements.
Given a model relating observable and hidden variables, its objective is to estimate the latter from the former. 
Since its introduction more than three decades ago, the field has found applications in traffic inference, performance estimation, and topology reconstruction. 
Early work relied primarily on statistical methods, such as maximum likelihood and Bayesian inference, 
whereas recent approaches have increasingly adopted machine learning techniques.
This work addresses the inference of the origin--destination (OD) traffic matrix in an IP/MPLS transit network with known topology and accurate link traffic measurements. 
Although link utilization is routinely monitored for operational purposes, estimating OD traffic is essential for network planning and congestion prevention. 

The problem differs from classical network tomography in two important respects: 
MPLS networks employ Equal-Cost Multi-Path (ECMP) routing, which distributes traffic across multiple shortest paths, 
and conventional formulations often rely on probabilistic assumptions while treating successive observation intervals independently, 
leading to over-parameterized and ill-conditioned estimation problems.
To address these limitations, we propose a data-driven framework that models traffic over the entire observation horizon using a piecewise linear kernel,
whose parameters are partially fitted from empirical measurements. 
The proposed formulation avoids distributional assumptions and independence hypotheses for unobservable variables, 
while representing ECMP routing as a linear transformation with rational coefficients, generalizing the boolean routing matrices adopted in previous work.
Because real-world measurements provide incomplete and corrupted OD information, synthetic traffic demands are generated to construct a complete reference matrix. These demands are routed over the ISP's operational topology, enabling an independent evaluation of the reconstruction method. Experimental results show that the proposed kernel accurately captures traffic dynamics with relatively few parameters compared with the number of observations. Finally, although the fitting problem is formulated as a least-squares optimization, its large-scale and non-standard structure requires a dedicated solution algorithm, which constitutes an additional contribution of this work.
This paper introduces the problem and related literature, proposes a traffic profiling kernel, 
and formulates the inference problem as an optimization model. 
It then presents the real-world experimental setup, results, main findings, and future research directions.

\section{Problem Definition and Literature Review}\label{sec:probDescr}

\subsection{Problem Description}\label{sec:probMPLS}
The problem addressed in this paper arises in the context of a Tier-1 or Tier-2 Internet Service Provider (ISP) operating 
an IP/MPLS network \cite{rfc3031} and relying on the Label Distribution Protocol (LDP, \cite{rfc5036}) to establish Label Switched Paths (LSPs). 
The objective is to estimate the origin--destination (OD) traffic matrix, i.e., the traffic exchanged between pairs of nodes within the MPLS domain.
Operations and Maintenance staff regularly poll network devices using the Simple Network Management Protocol (SNMP, RFC 1157 \cite{rfc1157}) to collect traffic statistics. 
High-speed link interface counters--such as \texttt{ifHCInOctets} and \texttt{ifHCOutOctets}--are defined in the IF-MIB (RFC 2863 \cite{rfc2863}),
enabling operators to estimate average traffic across network interfaces even at speeds of hundreds of gigabits per second.
In contrast, standardized and reliable mechanisms for monitoring traffic on individual LSPs are not consistently supported across commercial routers.
Unlike conventional IP forwarding, where each router determines the next hop by inspecting the destination IP address, 
packets within an MPLS domain are forwarded according to short labels that identify their corresponding LSPs. 
If traffic statistics were available for every LSP, estimating the OD traffic matrix would be straightforward. 
In practice, however, only partial and potentially unreliable LSP measurements can be collected.

This work addresses this limitation by combining comprehensive interface traffic statistics
with partial LSP measurements to estimate the OD traffic matrix. 
The methodology is evaluated using data from the operational network of ANTEL (Administración Nacional de Telecomunicaciones, Uruguay), 
from which a parametric model of daily traffic profiles is derived and a realistic reference instance is constructed. 
The study also accounts for Equal-Cost Multi-Path (ECMP) routing, widely deployed in large IP networks, 
which distributes traffic across multiple shortest paths and substantially complicates OD matrix reconstruction.

\subsection{Related work}\label{sec:RelatedWork}
Network tomography is the study of inferring the internal characteristics of a network--such as traffic intensities, delays, loss rates, 
or topology--by solving inverse problems based on indirect measurements, including end-to-end observations and aggregated link data.
The paper \cite{Vardi01031996} is widely regarded as a foundational contribution to the field and is generally credited with introducing the term. 
It focuses on estimating the origin--destination (OD) traffic matrix, namely the traffic intensity between pairs of nodes, 
defined as the expected number of packets transmitted per unit time from each origin to each destination.
Since not every pair of nodes is necessarily able to communicate, a network with $n$ nodes may have at most $c \le n(n-1)$ effective directed OD pairs. 
The model assumes that traffic between each OD pair is routed along a single path at any given instant. 
These paths may be fixed or may evolve according to a stochastic routing process, 
such as the Markovian model considered in \cite{Vardi01031996,ross2014introduction}.
Regarding traffic generation, \cite{Vardi01031996} assumes that, during a given observation period $(k)$, 
the number of packets $X_j^{(k)}$ transmitted between each origin--destination pair $j$ ($1\le j\le c$) follows a 
Poisson distribution. 
Given an observation period $(k)$ and the routing configuration in effect during that period, 
the traffic observed on any link $i$ ($1\le i\le r$), denoted $Y_i^{(k)}$, 
equals the aggregate contribution of all OD pairs whose paths traverse that link. 
Since \cite{Vardi01031996} assumes independent OD traffic components, 
and because the sum of independent Poisson random variables is itself Poisson with parameter equal to the sum of the individual parameters \cite{ross2014introduction}, 
the estimation problem incorporates a system of linear equations.
Let $X^{(k)}=((X_j^{(k)}))$ denote the vector of packet counts for the $c$ OD pairs during observation period $(k)$,
and $Y^{(k)}=((Y_i^{(k)}))$ denote the vector of packet counts observed on the $r$ network links during the same period.
Finally, let $A^{(k)}$ denote the routing matrix at time slot $(k)$:
\begin{equation}\label{eq:routingMatrix1}
(A^{(k)})_{ij} =\left\{
\begin{array}{cl}
1 & \begin{array}{l}\text{if the traffic of origin--destination} \\  \text{pair } j \text{ traverses the link } i;\end{array} \\
0 & \begin{array}{l}\text{otherwise}.\end{array}
\end{array}\right.\end{equation}
Under these assumptions, the total aggregated flow on the links can be expressed as
\begin{equation}\label{eq:netTomography1}
Y^{(k)} = A^{(k)} X^{(k)},
\end{equation}
which establishes a linear relationship between the \emph{unobserved} OD traffic intensities $X^{(k)}$
and the \emph{observed} link traffic $Y^{(k)}$.
For sake of simplicity, we disregard the interval $(k)$ index whenever possible hereafter.
It is worth noting that \eqref{eq:netTomography1} is typically underdetermined, admitting multiple feasible solutions in practical applications. 
In \cite{Vardi01031996}, this issue is addressed by formulating the estimation of the OD traffic vector as a Maximum Likelihood Estimation (MLE) problem, 
where the nonnegative solutions to \eqref{eq:netTomography1} define the feasible region and the selected solution maximizes the likelihood function.
Additionally, \cite{Vardi01031996} exploits the Poisson nature of the observations by incorporating second-moment information,
effectively introducing a regularization analogous to $\ell_2$ (Ridge) regularization \cite{hoerl1970ridge}. 
However, this approach does not directly apply to our setting for four main reasons:
(i) the routing matrix $A$ is no longer boolean because of Equal-Cost Multi-Path (ECMP) routing;
(ii) modeling temporal traffic dynamics over realistic horizons requires many time intervals, 
substantially increasing the number of parameters;
(iii) OD traffic demands exhibit strong temporal correlations and cannot be assumed independent;
(iv) finally, our analysis relies solely on traffic measurements, without network alarm data, so changes in the routing matrix cannot be explicitly modeled. 
To mitigate this limitation, we simulate OD traffic over the ISP's operational network topology.

A subsequent milestone is the work of \cite{Tebaldi01061998}. 
Although motivated by a road transportation network rather than a telecommunications network, 
the underlying inverse problem is essentially the same. 
Building upon \cite{Vardi01031996}, the authors reformulate the estimation problem within a Bayesian framework.
As in \cite{Vardi01031996}, the routing matrix $A\in\mathbb{R}^{r\times c}$ is assumed to have full rank, 
so the constraints imposed by \eqref{eq:netTomography1} leave only $c-r$ degrees of freedom, 
further restricted by the nonnegativity of the Poisson intensities. 
Rather than enforcing these constraints explicitly during optimization,
\cite{Tebaldi01061998} employs Markov Chain Monte Carlo (MCMC) methods,
specifically Gibbs sampling and the Metropolis--Hastings algorithm \cite{gelman2013bayesian,robert2004monte},
to generate feasible samples by construction.
Although \cite{Tebaldi01061998} introduces several methodological advances,
it remains fundamentally an extension of the framework proposed in \cite{Vardi01031996}. 
Our work differs substantially because of the characteristics of IP/MPLS networks. 
Nevertheless, we retain the central idea of incorporating prior knowledge into the estimation process, 
replacing probabilistic priors with traffic profile models derived from empirical observations.

Recent research has increasingly shifted from classical statistical methods toward artificial intelligence,
particularly Deep Neural Networks (DNNs) and Convolutional Neural Networks (CNNs) \cite{lecun2015deep}.
These approaches have been applied to both network performance estimation and topology inference. 
Since the network topology is assumed known in our setting, this work focuses exclusively on reconstructing OD traffic matrices.
Although no machine learning techniques are employed, 
the proposed methodology can be interpreted as fitting a family of traffic-profile functions to empirical measurements.

The proposed traffic model is intended to represent average traffic over intervals of several minutes rather than the underlying continuous-time process.
Modeling traffic at finer temporal resolutions would require more sophisticated frameworks, 
including diffusion models and other machine-learning-based approaches for traffic synthesis \cite{sivaroopan2025comprehensive,sohl2015deep}. 
Accordingly, the present work assumes that short-term traffic fluctuations are adequately smoothed by multi-minute averaging.

\section{A Novel Kernel-Based Approach for Traffic Profile Modeling}\label{sec:kertraffprof}
This section introduces a piecewise linear traffic profile calibrated using real-world measurements collected from ANTEL, 
a state-owned telecommunications provider headquartered in Uruguay. 
During the observation period, its MPLS infrastructure comprised a heterogeneous set of commercial routers. 
Since frequent SNMP polling may incur excessive CPU load and information loss--particularly for the more numerous and less standardized LSPs--a 
5-minute sampling interval was adopted, as empirical evaluation showed it provides a reliable representation of network traffic.
As discussed in \secref{sec:probMPLS}, SNMP polling agents collect cumulative interface counters 
that increase with transmitted traffic and wrap around upon reaching their maximum value. 
By accounting for this behavior and the sampling interval, average traffic is estimated for each observation period. 

Although the network spans much of the American continent, 
its Points of Presence (PoPs) and customer base are concentrated within a limited number of time zones. 
Consequently, traffic exhibits a pronounced daily cycle, with minima typically occurring around 06:00 (UTC-3, Uruguay Time). 
While traffic is inherently bursty and amenable to stochastic modeling, 
such short-term dynamics lie beyond the scope of this work. 
Instead, we focus on average traffic, 
assuming that sustained high utilization is the primary indicator of potential congestion. 
Accordingly, temporal resolution is intentionally reduced to obtain a smoother traffic profile, 
yielding a preliminary dataset that facilitates the analysis.

\begin{figure}[htbp!]
\centerline{\includegraphics[width=0.85\columnwidth]{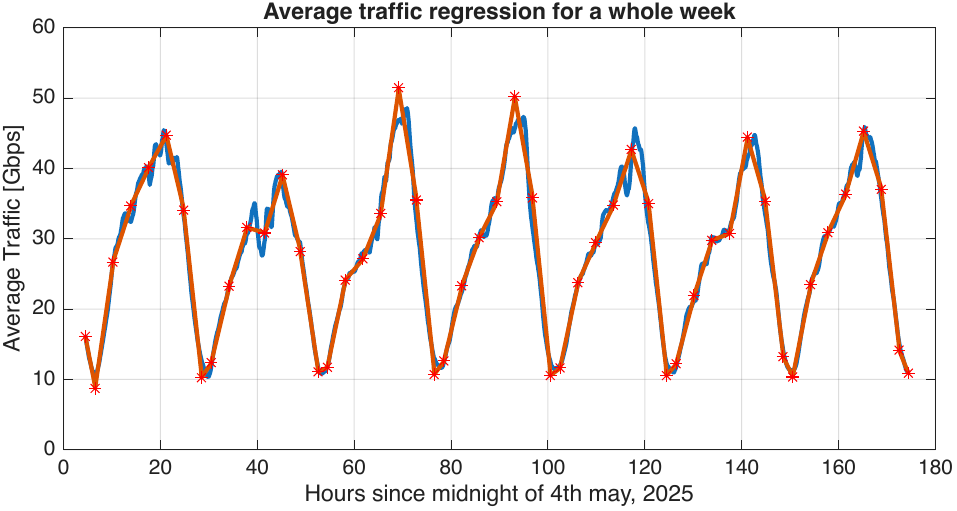}}
\caption{Overall link fitting between model [orange] and actual data [blue].}\label{fig:lagRegre}
\end{figure}

Selecting 4:30 AM and 6:30 AM as the boundaries of the daily traffic minima is consistent with the observed measurements.
Five additional breakpoints are then uniformly distributed throughout each day, 
while their values are optimized to improve the fit to the observations. 
By identifying the endpoints of the week with the beginning of the next weekly cycle, 
the resulting piecewise linear kernel requires only $(2+5)\times7+2=51$ free parameters, 
as the breakpoint timestamps $\{TS_1,\dots,TS_{51}\}$ are fixed \emph{a-priori}.
Let $\theta\in\mathbb{R}^{51\times1}$ denote the parameter vector, 
and let $f(t;\theta)$ be the profiling kernel, which estimates the traffic intensity at time $t$. 
Over one week, sampled every 5 minutes, 
the dataset contains $12\times24\times7+2\times12+1=2041$ observations, 
including the overlap with the following week. 
Thus, the model achieves a data-to-parameter ratio of approximately 40, indicating a low risk of overfitting.
To evaluate the ability of $f(t;\theta)$ to represent observed traffic,
let $y_i\in\mathbb{R}^{2041\times1}$ denote the vector of average traffic measurements for link $i$ ($1\le i\le 128$).
Estimating the optimal parameter vector $\theta^*$ amounts to a classical least-squares regression, 
minimizing the $\ell_2$ distance between $y_i$ and $f(t;\theta)$.
Applying this procedure to the 64 links of ANTEL's network (128 directed links) 
yielded a maximum relative deviation in aggregate traffic volume below 0.01\% for every link. 
A representative example of the fitting quality is shown in \figref{fig:lagRegre}, 
whose errors are close to the median values of both the aggregate-volume and pointwise-error metrics.
Regarding LSPs, the network under study comprises 31 nodes, 
yielding $c=31\times30=930$ directed tunnels under LDP signaling. Most carry negligible traffic.
Among the LSPs for which statistics are available, only 56 exhibit an average traffic volume above 3.5 Gbps, 
yet together they account for more than 90\% of the total network traffic. 
Traffic is also highly skewed: LSPs carrying less than 50 Mbps represent over 65\% of the sample,
while the busiest tunnel carries more than fifty times the traffic of the least-loaded among the top 56.
Applying the same least-squares fitting procedure to the traffic series $x_j\in\mathbb{R}^{2041\times1}$ 
of these 56 LSPs yields results comparable to those obtained for link traffic. The median relative deviation in aggregate traffic volume is only 0.285\%.

The existence of parameter vectors $\theta^*$ that accurately fit the kernel $f(t;\theta)$ to both link traffic ($y_i$) and LSP traffic ($x_j$)
provides a deterministic counterpart to the traffic-intensity variables of \cite{Vardi01031996,Tebaldi01061998}. 
Those works exploit the closure of Poisson counting processes under superposition, 
ensuring that OD flows and link traffic belong to the same family of random variables. 
Analogously, the proposed profiling kernel represents both quantities within a common parametric family. 
Moreover, unlike in \cite{Vardi01031996,Tebaldi01061998}, 
the number of available observations greatly exceeds the number of parameters to be estimated, 
substantially reducing the risk of overfitting.

Since the goal is to estimate the OD traffic profiles $((X_j))$ by fitting the kernel $f(t;\theta)$ to the observed link traffic $((Y_i))$, 
it is convenient to introduce a more compact notation after accounting for ECMP routing. 
Let $\Theta\in\mathbb{R}^{930\times51}$ denote the matrix whose $j$-th row is the parameter vector $\theta_j^\top$ associated with the $j$-th OD pair. 
Combining these parameters with the fixed breakpoint timestamps $TS$ defines the corresponding piecewise linear transformation.
Let $t$ be an observation instant satisfying $TS(1)\le t\le TS(51)$.
Then there exists a unique $p\in\{1,\dots,50\}$ such that
$TS(p)\le t\le TS(p+1)$, where, 
if $t=TS(p)$ for some $2\le p\le 50$, 
the lower interval is selected. 
Accordingly, $p$ defines the mapping $p:[TS(1),TS(51)]\rightarrow\{1,\dots,50\}$.
Let $t_q$ denote the $q$-th of the 2041 sampling instants, 
spaced 5 minutes apart over the interval $[TS(1),TS(51)]$,
and let $B\in\mathbb{R}^{51\times 2041}$ be as follows:
\begin{equation}\label{eq:pcwsMatrix}
\resizebox{0.91\columnwidth}{!}{$(B)_{ij}{=}\left\{
\begin{array}{cl}
1-\frac{t_q-TS(i)}{TS(i+1)-TS(i)} & \text{if } i{=}p(t_q)\text{ and } j{=}q; \\
\frac{t_q-TS(i-1)}{TS(i)-TS(i-1)} & \text{if } i{=}p(t_q){+}1\text{ and } j{=}q; \\
0 & \text{otherwise}.
\end{array}\right.$}
\end{equation}
Observe that $\Theta B\in\mathbb{R}^{930\times2041}$ provides an estimate of the row-wise concatenation of the vectors $((X_j))^\top$. 
Equivalently, it represents the estimated traffic intensity of every LSP at each observation instant obtained by evaluating the kernel $f(t;\theta)$.

\section{Problem Formulation and Algorithm}\label{sec:probFrmltn}
The remaining modeling aspect requiring further elaboration is the generalization of \eqref{eq:routingMatrix1} to capture ECMP behavior. 
A straightforward approach to constructing matrix $A\in\mathbb{R}^{128\times 930}$ is in \algoref{alg:createRoutingMatrix}.
\begin{algorithm}[b]
\algrenewcommand\algorithmicindent{0.5em}\small
\caption{Construction of the Routing Matrix $A$}\label{alg:createRoutingMatrix}
\begin{algorithmic}
\Require Directed graph $G=(V,E)$ with IGP weights $w(\cdot,\cdot)$
\Ensure Routing matrix $A$

\Procedure{TrffcBlnce}{$G,n_1,n_2,d,\mathit{NtTrffc}$}
    \State $S\gets\{n_3{\in}\Call{ngbr}{G,n_1}{:}\Call{dst}{n_1,n_2}{=}w(n_1,n_3){+}\Call{dst}{n_3,n_2}\}$
    \ForAll{$n_3\in S$}
        \State $\mathit{NtTrffc}(n_1,n_3)\gets
               \mathit{NtTrffc}(n_1,n_3)+d/|S|$
        \If{$n_3\neq n_2$}
            \State \Call{TrffcBlnce}
                {$G,n_3,n_2,d/|S|,\mathit{NtTrffc}$}
        \EndIf
    \EndFor
\EndProcedure

\vspace{0.5em}

\Function{CreateRoutingMatrix}{$G$}
    \State $A\gets\mathbf{0}_{|E|\times|V|(|V|-1)}$
    \ForAll{$(s,t)\in V\times V$ with $s\neq t$}
        \State $F\gets\mathbf{0}_{|V|\times|V|}$;\;
               \Call{TrffcBlnce}{$G,s,t,1,F$}
        \State $A[\mathrm{indx}(e),\,\mathrm{indx}(s,t)]\gets F(e)$
               \textbf{ for all } $e\in E$ with $F(e)>0$
    \EndFor
    \State \Return $A$
\EndFunction
\end{algorithmic}
\end{algorithm}
where \textsc{ngbr}$(G,n)$ returns the set of neighbors of $n$ in $G$, and \textsc{dst}$(x,y)$ is the shortest path length between $x$ and $y$, in $G$.
With this definition, and since the estimated traffic profiles for all origin--destination pairs and sampling instants can be written as $\bar{X}=\Theta B$,
the corresponding link traffic approximation after ECMP routing is given by
\begin{equation}\label{eq:lnkTrffEstimator}
\bar{Y}=A\bar{X}=A\Theta B.
\end{equation}
We seek the parameter matrix $\Theta$ that best approximates the observed link traffic $Y$ in the $\ell_2$ sense. 
For matrices $P,Q\in\mathbb{R}^{r\times s}$, this distance is generalized through the Frobenius inner product,
$\langle P,Q\rangle_F=\sum_{i=1}^{r}\sum_{j=1}^{s}P_{ij}Q_{ij}=\operatorname{tr}(P^\top Q)$,
where $\operatorname{tr}(\cdot)$ denotes the matrix trace. Hence,
$||Y-A\Theta B||_F^2=\langle Y-A\Theta B,Y-A\Theta B\rangle_F$,
and the estimation problem becomes
\begin{equation}\label{eq:bestFit}
\left\{\begin{array}{ll}
\displaystyle\min_{\Theta} & ||Y-A\Theta B||_F^2 \\[2mm]
\text{s.t.} & \Theta \ge 0 
\end{array}\right..
\end{equation}
The nonnegativity constraint reflects the physical nature of traffic. 
\eqref{eq:bestFit} is generally ill-posed and underdetermined, admitting multiple global minimizers. 
This ambiguity is critical, since the goal is not only to reproduce the observed link traffic but also to recover the underlying parameter matrix.
Since $\mathcal{L}(\Theta){=}||Y-A\Theta B||_F^2$ is a scalar-valued function of the matrix variable $\Theta$,
its derivative is expressed through the matrix gradient $\nabla_\Theta\mathcal{L}\in\mathbb{R}^{930\times51}$, 
given by $\nabla_\Theta\mathcal{L}(\Theta)=2A^\top(A\Theta B-Y)B^\top$.
To solve the resulting problem instances, 
we employ a steepest descent variant \cite{bertsekas1999nonlinear} based on this gradient with an exact line search to determine the step size:
\begin{equation}
\tau=\frac{\left\langle A^\top(Y-A\Theta B)B^\top,\,D\right\rangle_F}
{\left\langle A^\top ADBB^\top,\,D\right\rangle_F}.
\end{equation}
The algorithm also enforces the feasibility constraint $\Theta\ge0$ throughout the iterations.
Although it converges rapidly to a global minimizer, 
the particular solution obtained depends on the initial point because of the multiple solutions.

\section{Experimental Settings and Results}\label{sec:synthtctrfc}
\begin{figure}[htbp!]
\centerline{\includegraphics[width=0.9\columnwidth]{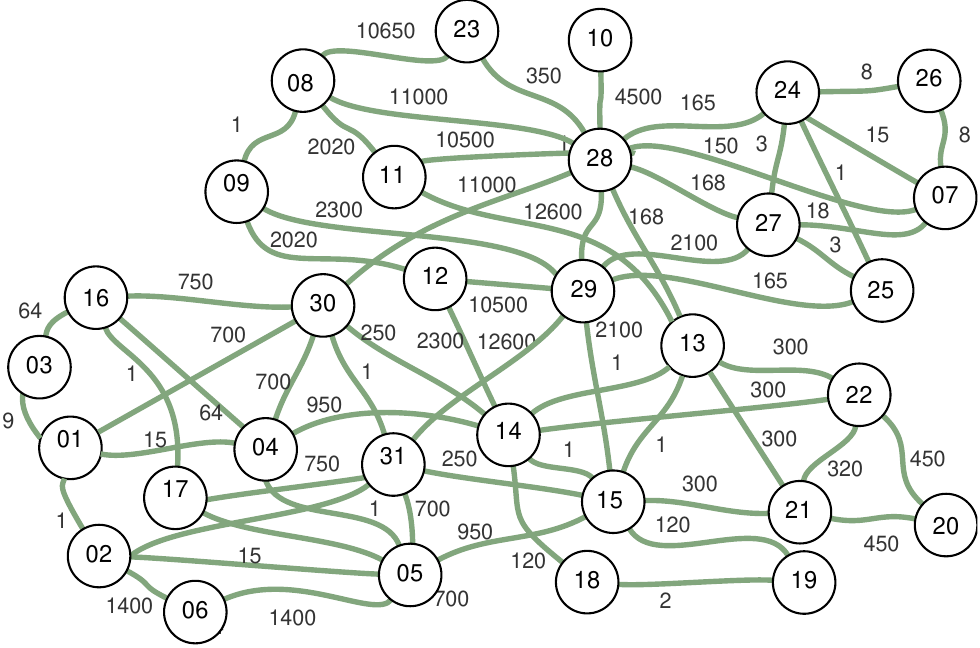}}
\caption{Topology of the network of ANTEL as of May 2025.}\label{fig:ANTELtopo}
\end{figure}

Experiments were performed on ANTEL's May 2025 network topology (see \figref{fig:ANTELtopo}), 
with $31$ nodes and $64$ links, each assigned a capacity of 1000 Gbps. 
Missing LSP statistics were imputed from synthetic OD traffic profiles by recombination, 
bounded diffusion ($\pm5\%$), and rescaling to match the observed traffic-volume distribution. 
ECMP routing was then simulated as $Y=AX$.
The immense impact of ECMP on the path diversity encoded in $A$ is illustrated in \tabref{tab:ecmpdistrib}, 
which summarizes the distribution of the 4464 link traversals across all origin--destination pairs.
The complete dataset, including $A$, $B$, $X$, $Y$, and the link and LSP indices, is available at
\url{https://www.fing.edu.uy/~crisso/antlNtTmgrphy.tar.bz2}.
\begin{table}[htbp!]
\caption{Distribution of Load Share on links after ECMP}
\begin{center}
\scalebox{0.85}{\begin{tabular}{r|r|c||r|r|c||r|r|c}
\hline
{\scriptsize\bf Share} & {\scriptsize\bf Freq.} & {\scriptsize\bf Percent.} & {\scriptsize\bf Share} & {\scriptsize\bf Freq.} & {\scriptsize\bf Percent.} & {\scriptsize\bf Share} & {\scriptsize\bf Freq.} & {\scriptsize\bf Percent.} \\
\hline
1/18 & 4 & 0.09\% & 2/9 & 9 & 0.20\% & 13/24 & 3 & 0.07\% \\
1/12 & 56 & 1.25\% & 1/4 & 576 & 12.90\% & 5/9 & 2 & 0.04\% \\
1/10 & 8 & 0.18\% & 3/10 & 7 & 0.16\% & 3/5 & 7 & 0.16\% \\
1/9 & 18 & 0.40\% & 1/3 & 320 & 7.17\% & 2/3 & 30 & 0.67\% \\
1/8 & 89 & 1.99\% & 3/8 & 27 & 0.60\% & 7/10 & 1 & 0.02\% \\
5/36 & 4 & 0.09\% & 7/18 & 4 & 0.09\% & 3/4 & 146 & 3.27\% \\
1/6 & 195 & 4.37\% & 2/5 & 8 & 0.18\% & 13/16 & 1 & 0.02\% \\
3/16 & 3 & 0.07\% & 5/12 & 2 & 0.04\% & 5/6 & 16 & 0.36\% \\
7/36 & 2 & 0.04\% & 7/16 & 24 & 0.54\% & 7/8 & 20 & 0.45\% \\
1/5 & 24 & 0.54\% & 4/9 & 4 & 0.09\% & 1 & 1472 & 32.97\% \\
5/24 & 6 & 0.13\% & 1/2 & 1376 & 30.82\% \\
\hline
\end{tabular}}
\end{center}\label{tab:ecmpdistrib}
\end{table}
The formulation in \eqref{eq:lnkTrffEstimator} readily accommodates changes in the set of considered tunnels. 
Excluding a subset only requires removing the corresponding columns of $A$ and rows of $\Theta$. 
This property enables an iterative refinement strategy, starting from the busiest tunnels and progressively incorporating additional ones until all 930 are included.
The optimization was performed in stages, exploiting this property and following the sequence of instances in \tabref{tab:instances} in reverse order.
\begin{table}[htbp!]
\caption{Overall performance metrics for problem instances}
\begin{center}
\scalebox{0.9}{\begin{tabular}{c||r|r|r|r|r}
\hline
{\scriptsize\bf Index} & {\scriptsize\bf Quantity} &  {\scriptsize\bf Percent.} & {\scriptsize\bf Volume~} & $\bm{||OD||^{err}_1}$ & $\bm{||Link||^{err}_1}$ \\[1mm]
\hline
1 & 930~~ & 100.00\% & 100.00\% & 46.59\%~~ & 0.00\%~~~ \\
2 & 127~~ & 13.66\% & 94.67\% & 38.84\%~~ & 1.32\%~~~ \\
3 & 102~~ & 10.97\% & 90.99\% & 36.36\%~~ & 2.54\%~~~ \\
4 & 78~~ & 8.39\% & 84.98\% & 40.13\%~~ & 4.48\%~~~ \\
5 & 63~~ & 6.77\% & 80.25\% & 45.09\%~~ & 5.92\%~~~ \\
6 & 50~~ & 5.38\% & 75.10\% & 52.56\%~~ & 8.52\%~~~ \\
7 & 40~~ & 4.30\% & 70.29\% & 58.10\%~~ & 13.49\%~~~ \\
8 & 34~~ & 3.66\% & 66.73\% & 65.49\%~~ & 15.42\%~~~ \\
9 & 25~~ & 2.69\% & 60.03\% & 74.14\%~~ & 21.13\%~~~ \\
\hline
\end{tabular}}\end{center}\label{tab:instances}
\end{table}
Instance 9 retains the 25 LSPs (2.69\% of 930) whose average traffic exceeds a prescribed threshold, 
yet these account for more than 60\% of the total traffic volume. 
Starting from $0^{25\times51}$, the optimization converges to $\Theta_9^*$ in a few seconds due to the small number of variables
and the favorable conditioning of the problem.
Instance 8 then lowers the threshold to incorporate additional LSPs, using $\Theta_9^*$ as the initial solution. 
This process is repeated until all 930 LSPs are included, 
yielding $\Theta_1^*$ in a few minutes. 

\begin{figure}[htbp!]
\centerline{\includegraphics[width=0.85\columnwidth]{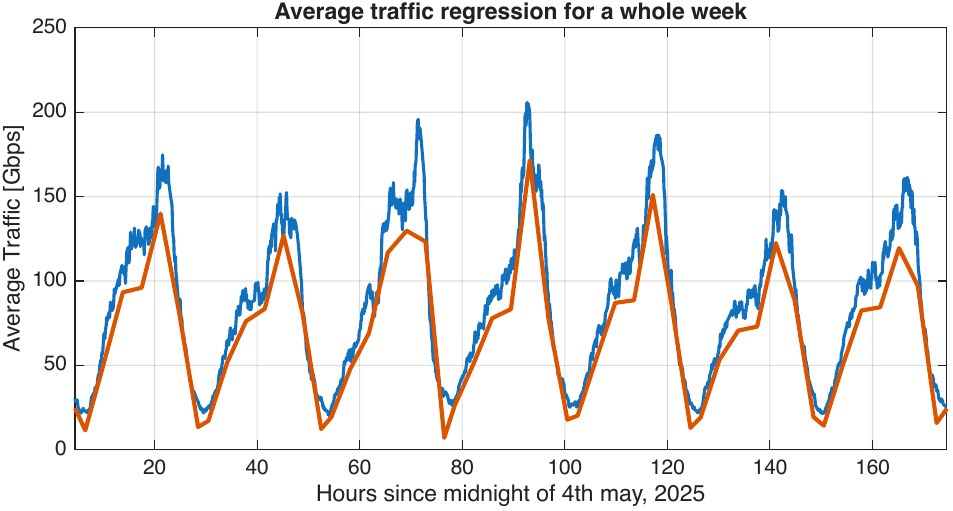}}
\caption{Mean OD fitting between model [orange] and actual data [blue].}\label{fig:meanFitting}
\end{figure}

The last column of \tabref{tab:instances} reports the relative $\ell_1$ error over the links, 
computed as the sum of the absolute differences between $Y$ and $A\Theta B$, normalized by the total observed traffic.
Instances with fewer tunnels than links cannot perfectly fit the observations. 
As more tunnels are incorporated, the approximation error decreases, 
reaching the levels shown in \figref{fig:lagRegre} for the full set of 930 LSPs.
The column $||OD||^{\mathrm{err}}_1$ reports the relative $\ell_1$ error 
of the reconstructed OD matrix with respect to the reference solution.
The OD reconstruction error attains its minimum at Instance 3, 
where approximately 10\% of the tunnels account for 90\% of the traffic, 
but increases thereafter. 
This suggests that the temporal constraints imposed by fitting many more observations than parameters, 
although beneficial, are insufficient to uniquely recover the OD traffic profiles. 
Nevertheless, considering that \figref{fig:meanFitting} corresponds to a typical profile with the median error among the 14 busiest tunnels for $\Theta_1^*$, 
the overall fitting is remarkable.

\section{Conclusions and Future Work}\label{sec:conclussions}
This work presents a novel linear traffic-profiling kernel and an optimization framework for inferring the OD traffic matrix of a network 
from its topology and link traffic statistics alone. 
The optimization problem admits multiple optimal solutions and only one corresponds to the a-priori unknown OD profiles. 
Combining an estimate of the relative traffic intensities with a progressive solution strategy over nested subproblems proved effective in reconstructing 
the profiles of the busiest tunnels. 
Future work includes incorporating additional constraints or regularization terms to exploit prior knowledge and improve reconstruction accuracy, 
as well as extending the framework to cope with unavoidable topology changes of networks.

\section*{Acknowledgment}
This work was partially supported by: Administraci\'on Nacional de Telecomunicaciones (ANTEL) and Programa de Desarrollo de las Ciencias B\'asicas (PEDECIBA), Uruguay.

\bibliographystyle{IEEEtran}

\end{document}